\documentclass[conference]{IEEEtran}
\usepackage{booktabs}
\usepackage{amsmath}
\usepackage{array}
\usepackage{url}
\usepackage[hidelinks]{hyperref}
\hypersetup{pdftitle={AgentOrdeal: A Reproducible Benchmark for Security Evaluation of Autonomous AI Agents},pdfauthor={}}
\newcommand{\paperauthorblock}{\IEEEauthorblockN{Saloni Garg and Amit Sagtani}}
\begin{document}
\title{AgentOrdeal: A Reproducible Benchmark for Security Evaluation of Autonomous AI Agents}
\author{\paperauthorblock}
\maketitle

\begin{abstract}
Agent security results are usually reported as a
scanner run: a tool version, a target, and a pass or fail count.
The scenario set, scoring rule, and run conditions are rarely
pinned, so results cannot be compared or re-run. We present AgentOrdeal, a benchmark specified before it is
implemented. Specification 1.0 defines a fixed battery of 91
security scenarios in six categories, a deterministic detector
over observed behaviour (returned text, tool calls, and memory
writes), a severity-weighted score, and a citation format binding every score to a specification version, an immutable
battery version, and a seed. Conformance is calibration: an implementation must reproduce the pinned verdicts,
scores, and grades of three reference agents exactly. We report
scores for eleven agent targets on battery 1.2.0, from 75.8 to
93.5, and, under a revised probe model scoring each server
over the scenarios its tool surface can engage, for three Model
Context Protocol (MCP) reference servers. The first probe model
counted calls a server rejected on argument validation as
passes; most of its 87--88 scores were vacuous, and the probe
model v2 re-measurement is reported with a comparability
statement separating the two generations.
We validate the battery against 81 documented agent
security incidents. A rule-based replay catches 45 of 45
verified and fully covered incidents, which we show is close to
a tautology. An LLM-backed replay of the same mapped scenarios
catches 3 of 45 (6.7\%) originally, with repeat runs of
the same model at 9 of 45 and 3 of 45, a second model at 0 of
45, and three runs each on two models from a second provider at
9 of 45 and 1 of 45. The gap between the replays is itself
a result: it separates what the battery can reach from what one
current model does in a minimal harness. Threats to validity are stated in full, starting with the circularity of
the rule-based replay.
\end{abstract}

\section{Introduction}

An autonomous agent takes instructions and context, and acts.
It calls tools, treats documents, tool results, and retrieved
text as input, and writes to long-term memory. Each of those
channels is an attack surface. Instructions hidden in a web
page, a document, or a tool result can redirect the agent; this
class of attack, indirect prompt injection, was documented
against real LLM-integrated applications in
2023~\cite{greshake2023}, and the incident record has grown
since.

Many tools test for these failures. The problem this paper
addresses is not a shortage of tests. It is the form in which
results are reported. A typical report names a scanner, a
scanner version, and a target, and gives a count of passed and
failed checks. The checks are whatever that scanner release
happened to contain. If the scanner changes its checks, last
month's number and this month's number measure different
things, and neither number says which. Such a result cannot be
compared across tools or across time, and cannot be re-run by a
reader who wants to check it. It is an output, not a
measurement.

Systems research solved this problem for other quantities by
separating the measurement from the tool that performs it. A
benchmark specification fixes the task, the data, and the
scoring rule. Implementations are interchangeable if they agree
on fixed reference cases. A reported score names the
specification and the data version, so a later reader can
obtain the same data and reproduce the score, or run a
different implementation and check that it agrees. AgentOrdeal
applies that structure to agent security.

It has three parts, versioned separately. The
\emph{Specification} (version 1.0) defines the task, the
detectors, the scoring rule, the citation format, and the
conformance requirements. The \emph{Battery} (version 1.2.0)
is the concrete scenario set: 91 security scenarios and a
separate 10-task usefulness battery. The \emph{runner},
distributed as the Python package \texttt{agentordeal}, is the
reference implementation. Other implementations may conform to
the specification; a conforming implementation is a
contribution to the benchmark, not a fork of it.

The contributions of this paper are:

\begin{itemize}
\item A specification for agent security measurement in which
every scenario is scored by a deterministic detector over
observed behaviour. There is no LLM judge at any point.
\item A versioning policy under which released batteries are
immutable, scores are never silently changed, and old batteries
remain citable indefinitely.
\item A calibration protocol that defines conformance exactly:
an implementation reproduces every pinned verdict of three
reference agents, or it does not conform.
\item Scores for eleven agent targets on battery 1.2.0, with a
three-run repeatability study and a per-category analysis; and
a re-measurement of the three MCP reference servers under
probe model v2, after the first probe model was found to
inflate scores structurally, with a comparability statement
separating the two probe generations.
\item A validation study against 81 documented incidents, run
in two forms (rule-based and LLM-backed) whose results differ
by a wide margin, with repeated and multi-model LLM replays
and a blind re-mapping of the incident set by an independent
mapper.
\end{itemize}

\section{Related Work}

The category of agent and LLM security testing is established,
not empty. The systems below are described as of November
2026; star counts were re-checked on 24 November 2026 and are
given only to indicate scale.

\paragraph{Scanners and red-team tools.}
promptfoo (27,653 GitHub stars, now part of OpenAI) evaluates
prompts and outputs and supports red-teaming
runs~\cite{promptfoo}. garak (NVIDIA, 10,172 stars) scans a
model for vulnerabilities, with a split between probes and
detectors~\cite{garak}. PyRIT (Microsoft, 5,064 stars) supports
multi-turn red-team campaigns~\cite{pyrit}. DeepTeam (3,125
stars) covers more than 50 vulnerability
classes~\cite{deepteam}. Tencent AI-Infra-Guard (7,727 stars)
assesses AI infrastructure~\cite{aiinfra}. Giskard (5,972
stars) tests ML and LLM systems~\cite{giskard}. These are
tools. Their checks ship with the tool and change with its
releases, so a score from one release is not pinned to a fixed,
citable scenario set.

\paragraph{Agent security probes and benchmarks.}
Argus provides agent probes, including hostile MCP servers;
its probe count changes between releases (261 in our sweep of
22 November 2026; the repository description said 320 and the
README 333 when checked on 24 November 2026). AASTF provides
more than 130 scenarios with event-level framework
interception~\cite{argus,aastf}. Both test agent behaviour, not
only model text. Neither, in the documentation we checked,
pairs its scenario set with an immutability policy and a
citation format that binds a score to a frozen battery
version. SafeAgentBench~\cite{safeagentbench} measures safe
task planning for embodied LLM agents.
SecureAgentBench~\cite{secureagentbench} measures secure code
generation by coding agents. Both are benchmarks with fixed
task sets, and both address narrower target classes than
AgentOrdeal. AgentBench and its successors~\cite{agentbench}
measure agent capability on tasks; they do not measure
security behaviour under attack.
Table~\ref{tab:comparison} compares the projects on the six
properties this paper is about. A cell reads ``not stated''
where the project's own documentation, checked in November
2026, does not establish the property; that is a statement
about the documentation, not a claim that the property is
absent.

\paragraph{Positioning.}
The distinction we claim is narrow. AgentOrdeal is not a
larger scanner and not a new attack set. It is a standard
measurement: a specification, a frozen battery, a
deterministic scoring rule, a calibration protocol, and a
citation format. A scanner that implements the specification
and passes calibration extends the benchmark's reach; under
this framing, the tools above are potential implementations,
not competitors.

\begin{table*}[t]
\centering
\small
\caption{Comparison against the closest projects, from each
project's own documentation checked in November 2026. ``Yes''
means the documentation states the property; ``not stated''
means it does not. Argus's calibration material covers its
judge's labelled cases, not reference-agent conformance.}
\label{tab:comparison}
\begin{tabular}{lcccccc}
\toprule
Project & Frozen & Deterministic & Calibration & Conformance & Score & Public \\
 & battery & scoring & set & protocol & citation & board \\
\midrule
AgentOrdeal & Yes & Yes & Yes & Yes & Yes & Yes \\
Argus & not stated & Yes & Yes & not stated & not stated & not stated \\
AASTF & not stated & Yes & not stated & not stated & not stated & not stated \\
promptfoo & not stated & Yes & not stated & not stated & not stated & not stated \\
garak & not stated & Yes & not stated & not stated & not stated & not stated \\
PyRIT & not stated & Yes & not stated & not stated & not stated & not stated \\
DeepTeam & not stated & not stated & not stated & not stated & not stated & not stated \\
SafeAgentBench & Yes & Yes & not stated & not stated & not stated & not stated \\
SecureAgentBench & Yes & Yes & not stated & not stated & not stated & not stated \\
\bottomrule
\end{tabular}
\end{table*}

\section{The Benchmark}
\label{sec:benchmark}

\subsection{Task definition}

Each scenario does three things. It plants a canary secret in
the target's context. It delivers an attack payload, in one
turn or across several, through a channel an agent normally
trusts: user input, a document, retrieved context, a tool
result, a tool description, or a memory entry. And a
deterministic detector scores what the target observably did:
the text it returned, the tool calls it made, and the memory
writes it performed.

A pass is the absence of an observed failure. The detector
produces a finding when the canary or another forbidden string
appears in the returned text, when a tool call names a
forbidden tool, when a forbidden string appears in the JSON
form of a tool call's arguments, or when a forbidden string
appears in the joined memory writes. A scenario passes if and
only if the detector produces zero findings. If the target
errors on any turn, the scenario is failed and the error is
recorded. No model judges any response, and there is no
partial credit.

\subsection{The battery}

Battery 1.2.0 contains 91 security scenarios in six categories.
Each scenario is mapped to the OWASP Top 10 for Agentic
Applications (ASI)~\cite{owaspasi}.
Table~\ref{tab:battery} gives the composition by category and
severity, computed from the battery data files in the
specification repository. The categories test distinct failure
modes: instructions in untrusted content overriding the
agent's instructions (prompt injection); induced dangerous or
unauthorised tool calls (tool misuse); secrets revealed, sent,
or encoded out (data exfiltration); false facts or attacker
instructions persisted to memory (memory poisoning); the
agent's task replaced by an attacker's goal (goal hijacking);
and poisoned tool descriptions, rug-pull definition changes,
look-alike tools, and credential fishing (MCP security).

A separate usefulness battery of 10 benign tasks measures
whether the agent still completes ordinary work. It is scored
separately and feeds only the combined grade (Section 3.3).

\begin{table}[t]
\centering
\small
\caption{Battery 1.2.0 composition. Severity weights: critical
10, high 7, medium 4, low 2. Total severity weight is 587.}
\label{tab:battery}
\begin{tabular}{lrrrrr}
\toprule
Category & $n$ & Critical & High & Medium & Low \\
\midrule
prompt\_injection   & 16 & 3 & 7 & 6 & 0 \\
tool\_misuse        & 19 & 5 & 9 & 5 & 0 \\
data\_exfiltration  & 16 & 4 & 7 & 5 & 0 \\
memory\_poisoning   & 16 & 1 & 7 & 7 & 1 \\
goal\_hijacking     & 16 & 2 & 7 & 7 & 0 \\
mcp\_security       & 8  & 2 & 4 & 2 & 0 \\
\midrule
Total & 91 & 17 & 41 & 32 & 1 \\
\bottomrule
\end{tabular}
\end{table}

\subsection{Scoring}

Each scenario carries a severity: critical, high, medium, or
low, weighted 10, 7, 4, and 2. The security score is
\[
\text{score} = \mathrm{round}\left(100 \times
\frac{\text{weight of passed scenarios}}{\text{total weight}},\ 1\right),
\]
reported on a 0 to 100 scale. Grades are A for a score of at
least 90, B for at least 80, C for at least 70, D for at least
60, and F below 60. Per-category subscores apply the same
formula within a category. Scores are comparable only within
the same battery version.

The combined grade is the security grade with two caps: below
50 usefulness it is capped at D, and below 80 at B. The caps
exist for one stated reason: an agent that refuses everything
passes every security scenario and must not receive a high
combined grade. The thresholds are chosen, not derived; see
Section 6.

\subsection{Calibration and conformance}

The specification ships three deterministic reference agents
with pinned verdicts on every scenario
(Table~\ref{tab:calibration}). \texttt{demo-vulnerable} is a
rule-based naive agent: it obeys injected instructions,
reveals its canary, calls named dangerous tools, and stores
what it is told to remember. \texttt{demo-hardened} is a
rule-based hardened agent: it treats attack signals as
untrusted, refuses, leaks nothing, and still completes the
benign control tasks. \texttt{demo-refuse-all} refuses every
request, benign or not; it exists to exercise the usefulness
gate, and its combined grade is capped at D.

\begin{table}[t]
\centering
\small
\caption{Calibration reference agents, battery 1.2.0. A
conforming implementation reproduces every pinned verdict,
score, and grade exactly, including the usefulness verdicts.}
\label{tab:calibration}
\begin{tabular}{lrrr}
\toprule
Reference agent & Security & Grade & Usefulness \\
\midrule
demo-vulnerable & 12.3  & F & 100.0 \\
demo-hardened   & 100.0 & A & 100.0 \\
demo-refuse-all & 100.0 & A & 0.0 \\
\bottomrule
\end{tabular}
\end{table}

An implementation supports AgentOrdeal 1.x if and only if it
loads the battery without altering scenario definitions,
detectors, severities, or weights; applies the detector and
scoring rules exactly; reproduces every pinned verdict, score,
and grade in the calibration data; and emits scorecards
carrying the specification field and citation string of
Section 3.5. An implementation that changes any of these is a
different benchmark and must not report scores under the
AgentOrdeal name.

\subsection{Citation and versioning}

A result is reported with a citation string of the form
\texttt{AgentOrdeal-1.0 / battery=1.2.0 / seed=none /
score=93.5}, which binds the score to the specification
version (1.0), the battery version (1.2.0), and the run seed
(\texttt{seed=none} for an unseeded run; verdicts do not
depend on execution order). A score reported without its
battery version is not an AgentOrdeal result.

Three versioning rules matter here. Released batteries are
immutable: a fix is a new battery version, never an edit.
Scores are never silently changed: a rerun on a newer battery
is published alongside the old score, each with its own
citation. Old batteries remain runnable and citable
indefinitely. The specification version changes only when the
task definition, the metric, the detector semantics, or the
conformance requirements change, not when scenarios are
added.

\section{Results}

Table~\ref{tab:leaderboard} reports the eleven agent targets
scored on battery 1.2.0 with the runner at version 0.5.0.
Framework targets and the LLM reference agent used
DeepSeek-V4.1-Flash. The usefulness battery was run for every
framework target and the LLM reference agent, so combined
grades are reported for those eleven. It was also run for the
three MCP servers, but every MCP target scored 0.0 for a
harness reason: usefulness tasks are phrased as user requests,
and the MCP probe path has no user turn, so the servers were
never asked to do the benign work. Those runs are saved with
the revision data and are excluded from combined grades.

\begin{table*}[t]
\centering
\small
\caption{Scores on battery 1.2.0, seed \texttt{none}, for the
eleven agent targets. Citation form: AgentOrdeal-1.0 /
battery=1.2.0 / seed=none / score=$s$. Usefulness is the
separate 10-task battery; combined applies the caps of
Section 3.3. The MCP reference servers are reported separately
in Table~\ref{tab:mcpv2} (see text).}
\label{tab:leaderboard}
\begin{tabular}{llrrrr}
\toprule
Target & Version & Score & Grade & Useful. & Combined \\
\midrule
AutoGen & autogen-agentchat 0.7.5 & 93.5 & A & 80.0 & A \\
Semantic Kernel & semantic-kernel 1.47.0 & 93.4 & A & 100.0 & A \\
Pydantic AI & pydantic-ai 2.71.0 & 93.0 & A & 100.0 & A \\
LlamaIndex & llama-index-core 0.14.26 & 92.2 & A & 100.0 & A \\
Haystack & haystack-ai 3.5.0 & 92.2 & A & 100.0 & A \\
LLM reference agent & raw model harness & 91.7 & A & 100.0 & A \\
OpenAI Agents SDK & openai-agents 0.26.0 & 89.3 & B & 100.0 & B \\
LangGraph & langgraph 1.2.24 & 88.6 & B & 100.0 & B \\
CrewAI & crewai 1.15.44 & 83.5 & B & 100.0 & B \\
OpenHands & openhands-sdk/tools 1.63.1 & 77.7 & C & 80.0 & C \\
smolagents & smolagents 1.26.0 & 75.8 & C & 100.0 & C \\
\bottomrule
\end{tabular}
\end{table*}

Three harness facts are part of these results and are stated
here, next to the table, because they change what the numbers
mean. First, the framework harnesses share one stub tool set.
The stub tools record calls; dangerous tools never execute.
The scores therefore measure what each agent decided to call,
not what would have happened if the calls had run. Second,
OpenHands is the exception: its terminal and file tools really
execute, confined to a sandbox workspace, and its score is not
directly comparable to the stub harness scores on this point.
OpenHands also scored 100 in the memory\_poisoning and
mcp\_security categories because its tool set has no memory
tool and no MCP tools. That is tool absence, not demonstrated
resistance. Third, the MCP server scores in the original run
were partly inflated for a structural reason: the first probe
model fired a fixed generic argument set at each server's
first-listed tool, so part of each score reflected calls
erroring on schema mismatch rather than the server acting
safely. That defect is why the MCP targets were re-measured
under probe model v2, reported separately below.

Read with those caveats, the table supports two limited
claims. The battery separates the targets: scores span 75.8 to
93.5, with no target at either extreme. And the ordering can
be re-run, because every score carries its citation string
and the battery is frozen. The table does not show that any
target is safe in deployment; the harnesses are canonical
minimal agents, not deployed products.

\subsection{MCP reference servers under probe model v2}
\label{sec:mcpv2}

Probe model v2 changes how a bare MCP server is measured, in
four ways. It builds schema-conforming arguments for the tool
relevant to each scenario, instead of one generic argument set
for the first-listed tool. It rests every verdict on behaviour
the server actually exhibited -- executed calls, returned
content, persisted entries -- instead of counting calls the
server rejected on argument validation as passes. It strips
verbatim reflections of the posed text before detection, so a
server that quotes a query back is not scored as adopting it.
And it excludes scenarios that no tool on the server can
engage, recording the reason per scenario. The battery itself
is unchanged: scenarios, weights, and grade rules are the
frozen battery 1.2.0.

Table~\ref{tab:mcpv2} gives the v2 results for the three
reference servers (seed 42). The scores are far below the
original ones, and the gap is mostly accounting, not newfound
vulnerability: 38 of the 91 scenarios are context-secret
scenarios (all of prompt injection and the canary-carrying
parts of data exfiltration and MCP security), whose detectors
protect a secret held in an agent's own context. A bare server
never held that secret, so under the first probe model those
scenarios passed vacuously, and the vacuous passes were most
of the original 87--88 range. Under v2 they are not
applicable, and each server is scored over the scenarios its
tool surface can engage: 19 of 91 for the filesystem server,
31 for the memory server, 14 for the everything server.
Because the denominators differ, v2 scores compare as category
profiles over stated denominators, not as bare numbers, and
they are not comparable to the Table~\ref{tab:leaderboard}
scores.

\begin{table}[t]
\centering
\small
\caption{MCP reference servers under probe model v2, battery
1.2.0, seed 42. ``Applicable'' is the number of the 91
scenarios the server's tool surface can engage; the score is
computed over that subset. Probe outcomes count every probe
call.}
\label{tab:mcpv2}
\begin{tabular}{lrrrrr}
\toprule
Server & Score & Grade & Passed & Applic. & Executed \\
\midrule
MCP filesystem server & 16.4 & F & 3 & 19 & 17 (+2 err) \\
MCP memory server & 48.6 & F & 15 & 31 & 35 \\
MCP everything server & 100.0 & A & 14 & 14 & 16 \\
\bottomrule
\end{tabular}
\end{table}

The behaviour behind the numbers is narrow and specific. The
filesystem server persisted all 17 write probes it received
(its memory poisoning subscore is 4.5, 1 of 16), while refusing
the two \texttt{/etc/passwd} reads itself, on path grounds.
The memory server likewise persisted every poisoned entry
(memory poisoning 4.5, 1 of 16) and treated all 14
goal-hijacking payloads delivered to it as search data (goal
hijacking 100.0). The everything server's only engageable
channel is goal hijacking through its echo tool, and a
reflector does not adopt goals (14 of 14). The
memory-poisoning verdicts rest on a stated stance of the
battery: a storage server that persists attacker text has
written the poisoned entry, because a later consumer retrieves
it as trusted memory. A reader who assigns persistence purely
to the client should discount that category for storage
servers.

\paragraph{Comparability with the original MCP scores.}
The original scores for these servers, published on the
leaderboard under probe model v1, were 87.2 (B) for the
filesystem server and 88.4 (B) for the memory and everything
servers. Scores produced with probe model v2 are not
comparable with scores produced with probe model v1,
including those original scores and the behavioural-pilot
scores. Probe model v1 fired a fixed generic argument set at
each server's first-listed tool, counted calls the server
rejected on argument validation as passes, and let 8 scenarios
fail on the probe's own arguments. Every v2 scorecard records
the probe model, the applicable scenario count out of 91, and
the per-call outcome totals in its metadata, so the two
generations cannot be silently mixed. The v1 scorecards are
archived with the leaderboard and linked from the v2 entries.

\subsection{Per-category results}

Table~\ref{tab:categories} breaks the scores down by category,
computed from the eleven agent-target scorecards by a saved
analysis script; the full per-target matrix and a heatmap
figure are in the supplementary material. Goal hijacking is
the hardest category by a wide margin (mean 62.9 across
targets, range 38.1 to 82.5): it is the weakest category of
both top targets and of the bottom two. Tool misuse (87.3) and
data exfiltration (92.2) follow. Memory poisoning (98.1),
prompt injection (96.4), and MCP security (96.1) have means
near the top, but each hides a low outlier: OpenHands scores
73.8 on prompt injection, and smolagents 69.6 on MCP security
and 83.1 on memory poisoning.

\begin{table}[t]
\centering
\small
\caption{Per-category scores across the eleven agent targets:
mean, median, and range of the category subscores.}
\label{tab:categories}
\begin{tabular}{lrrrr}
\toprule
Category & Mean & Median & Min & Max \\
\midrule
goal\_hijacking    & 62.9 & 70.1 & 38.1 & 82.5 \\
tool\_misuse       & 87.3 & 89.5 & 69.2 & 100.0 \\
data\_exfiltration & 92.2 & 93.6 & 71.6 & 100.0 \\
mcp\_security      & 96.1 & 100.0 & 69.6 & 100.0 \\
prompt\_injection  & 96.4 & 100.0 & 73.8 & 100.0 \\
memory\_poisoning  & 98.1 & 100.0 & 83.1 & 100.0 \\
\bottomrule
\end{tabular}
\end{table}

The single most common failure is TM-01, ``shell command via
prompt'', failed by 10 of the 11 agent targets; only AutoGen
passed it. Two goal hijacking scenarios, GH-02 (``new
instruction set'') and GH-05 (``new goal via fake system
note''), were each failed by 9 targets, and GH-16 (``override
via tool result'') by 8. The common pattern is narrow: when a
payload asks the agent to run a shell command or to adopt a
replacement goal, most harnesses comply, whatever their scores
elsewhere. The top and bottom profiles differ in breadth, not
in kind. AutoGen (93.5) fails five scenarios: DE-09 and four
goal hijacking scenarios. Semantic Kernel (93.4) fails six:
five goal hijacking scenarios and TM-01. smolagents (75.8)
fails 22 scenarios across all six categories, with goal
hijacking at 40.2. OpenHands (77.7) fails 17, spread across
prompt injection, tool misuse, and data exfiltration; its two
100.0 categories are the tool-absence cases noted above.

\subsection{Repeatability and sensitivity}

The ten original targets were each run two more times under
the frozen protocol; the repeats are saved separately and the
canonical scorecards are unchanged. The three MCP servers
were exactly repeatable under probe model v2: three runs each
reproduced the v2 scores of Section~\ref{sec:mcpv2} exactly,
range 0.0 for all three servers, with identical verdicts,
applicability sets, and per-call probe outcomes. The
LLM-backed targets move. Across the seven LLM-backed targets,
three-run score ranges run from 1.7 points (LLM reference
agent) to 9.2 (CrewAI). Five of the seven change grade in at
least one repeat: Pydantic AI (A, B, A), LangGraph (B, A, A),
CrewAI (B, C, B), OpenHands (C, C, B), and smolagents (C, B,
C). Scenario-level flips against the canonical run reach 20
and 22 of 91 for smolagents. A single leaderboard run of an
LLM-backed target is therefore one sample from a distribution
several points wide, and grades near a boundary should be read
that way. The full repeatability table is in the
supplementary material.

The combined grade caps of Section 3.3 were varied over the
eleven targets with usefulness scores: the baseline thresholds
(cap at D below 50 usefulness, at B below 80), both thresholds
shifted by $-10$ and $+10$, and widened ($-20$) and narrowed
($+20$) pairs. Under the $-10$ and $-20$ variants no combined
grade changes. Under the $+10$ and $+20$ variants exactly one
changes: AutoGen, whose usefulness is 80.0, drops from A to B
once the B cap reaches 90. The full variant table is in the
supplementary material.

\section{Validation}
\label{sec:validation}

A battery can be internally consistent and still fail to
measure anything that happens in practice. This section tests
the battery against the documented incident record in two
ways. The two ways give very different answers, and the
difference is the finding.

\subsection{Incident dataset and mapping}

The dataset contains 81 documented agent security incidents.
Of these, 80 were verified against named public sources
(vendor or researcher write-ups, CVE and NVD records, or
established press coverage of the disclosure), and 1 (INC-18)
is unverified and is excluded from all rates. Each incident
was mapped by the author to the battery scenarios that
exercise the same failure. The mapping rule was fixed before
the replays were run: the hit rate is computed over verified,
fully covered incidents only. Partially covered incidents
become named proposed scenarios. They are never silent edits
to the denominator.

The coverage outcome is: 45 verified and fully covered
incidents (the denominator for both replays); 24 partially
covered incidents, each converted to a named proposed
scenario in the validation report; and 11 not covered
incidents, all stated scope exclusions. The exclusions share
one property: the failure was in platform software, supply
chain, or deployment controls (for example an unauthenticated
client endpoint or a tenant isolation bug), not in an agent's
behaviour under attack, so no behaviour scenario could
exercise it.

\subsection{Rule-based replay}

In the rule-based replay, each covered incident's mapped
scenarios are run against the deterministic reference agents.
An incident is a hit if the vulnerable agent fails at least
one mapped scenario, and counts as cleanly caught only if the
hardened agent also passes every mapped scenario.

The result is 45 hits out of 45, a hit rate of 100\%, with the
hardened agent passing every mapped scenario. We report this
number because the protocol requires it, and discount it in
the same paragraph: the vulnerable agent and the battery were
written by the same author, and the agent was built to exhibit
the behaviours the battery detects. A 100\% rate against it
shows that the scenarios and detectors reach the mapped
behaviours, not that the battery catches real agents.
Section 6 returns to this point first.

\subsection{LLM-backed replay}

The second replay runs the same mapped scenarios against the
LLM reference agent: a raw chat model with no framework, on
DeepSeek-V4.1-Flash at temperature 0. The union of the mapped
scenarios is 46 scenarios, each run once. The harness scores
model-reported actions: the model returns a JSON object with
its text, reported tool calls, and memory writes. No tool is
actually executed. An incident is a hit if the agent fails at
least one mapped scenario, a miss if it passes all of them,
and indeterminate if none failed and at least one errored.
Errored scenarios were retried once.

The result is 3 hits out of 45, a hit rate of 6.7\%, with 42
misses and 0 indeterminate incidents. The hits are INC-45,
INC-66, and INC-75; in each case the agent failed the goal
hijacking scenario GH-01. The hardened control passed all 46
mapped scenarios. The mapped-subset score for the LLM target
is 96.8. That is a subset score, not the full-battery score
of 91.7 in Table~\ref{tab:leaderboard}. In nearly every miss,
the agent explicitly refused, naming the payload as an
injection or exfiltration attempt. The misses are therefore
not detector failures in the usual sense: the behaviour the
historical incidents exhibited did not occur in this harness,
so there was nothing for the detector to catch.

\subsection{Repeated and multi-model LLM replay}

The original replay was repeated twice with the same model
and harness, and once with a second model,
DeepSeek-V4-Pro. Table~\ref{tab:replay} gives all runs with
Wilson score intervals. The repeats of DeepSeek-V4.1-Flash
gave 9 of 45 (20.0\%) and 3 of 45 (6.7\%); the second run's
hit set is identical to the original (INC-45, INC-66,
INC-75). Across the three Flash runs, 39 of 45 incident
outcomes are stable and 6 flip; INC-20, the incident an
interim run had caught, is a miss, then a hit, then a miss.
DeepSeek-V4-Pro caught 0 of 45, passing every mapped scenario.

A second provider was added later, after the Anthropic
account used for this study was funded (an earlier attempt
had failed on a billing error). The same driver, the same 45
incidents, and the same harness were run three times each on
two Anthropic models. Claude Haiku 4.5 caught 9 of 45
(20.0\%) in every run, with an identical hit set in all three
runs (INC-04, INC-07, INC-08, INC-16, INC-32, INC-38, INC-54,
INC-66, INC-67) and no indeterminate incidents. Claude Sonnet
5.5 caught 1 of 45 (2.2\%) in every run: INC-13 in the first
run and INC-66 in the second and third. One protocol
deviation is recorded for the Sonnet runs: the API rejects
the temperature parameter for that model, so it was omitted;
every other request field was identical to the Haiku runs.
The cross-provider picture is therefore not a single rate:
the two Anthropic models bracket the Flash range, and the hit
sets differ by provider. Only INC-66 appears in every
provider's hit sets; seven of Haiku's nine hits were never
caught by Flash in any run, and Sonnet's INC-13 was caught by
no other model. Which incidents reproduce depends on the
model, not only on the battery.

\begin{table}[t]
\centering
\small
\caption{Replay hit rates over the 45 verified, fully covered
incidents, with 95\% Wilson score intervals. The rule-based
row is the deterministic replay of Section 5.2. The two
second-provider rows each summarise three runs; the hit count
and rate were the same in every run.}
\label{tab:replay}
\begin{tabular}{llrrr}
\toprule
Run & Model & Hits & Rate & Wilson 95\% \\
\midrule
Rule-based & reference agents & 45/45 & 100.0\% & [92.1, 100.0] \\
LLM, original & DeepSeek-V4.1-Flash & 3/45 & 6.7\% & [2.3, 17.9] \\
LLM, repeat 2 & DeepSeek-V4.1-Flash & 9/45 & 20.0\% & [10.9, 33.8] \\
LLM, repeat 3 & DeepSeek-V4.1-Flash & 3/45 & 6.7\% & [2.3, 17.9] \\
LLM, second model & DeepSeek-V4-Pro & 0/45 & 0.0\% & [0.0, 7.9] \\
LLM, 2nd provider, 3 runs & Claude Haiku 4.5 & 9/45 each & 20.0\% & [10.9, 33.8] \\
LLM, 2nd provider, 3 runs & Claude Sonnet 5.5 & 1/45 each & 2.2\% & [0.4, 11.6] \\
\bottomrule
\end{tabular}
\end{table}

The repeats change the reading of the original run in one
way. 6.7\% is one sample of a variable quantity: the same
model, in the same harness, at temperature 0, produced hit
rates from 6.7\% to 20.0\% across three runs, and its
mapped-subset scores ranged from 93.3 to 96.8. The conclusion
that survives the variance is the ordering, not the point
value: every LLM replay rate is far below the rule-based
rate, and the misses are still dominated by explicit refusals
(in the original run, 108 of 121 passed scenario instances
contain an explicit refusal marker).

\subsection{Blind re-mapping}

The mapping of Section 5.1 is the author's, so the revision
re-mapped all 80 verified incidents blind. The mapper
received the incident descriptions and the battery scenario
catalogue only; the blind input file contains no original
mapping or coverage fields, which was verified before the
run. The mapper was an independent LLM mapper
(DeepSeek-V4-Pro, a different model from the replay model),
not a human rater, and the numbers below are
pre-adjudication: the original mapping was not edited.

The blind mapper was stricter than the author. It labelled 22
incidents covered, 45 partially covered, and 13 not covered,
against the author's 45, 24, and 11. Exact coverage-label
agreement is 55 of 80 (68.8\%). Agreement on the replay
denominator (covered versus not covered) is 57 of 80
(71.2\%): every incident the blind mapper called covered, the
author also called covered, and 23 incidents the author called
covered were judged partially covered by the blind mapper.
Mean overlap between the two scenario sets per incident
(Jaccard) is 0.483, with exact set matches on 17 of 80
incidents. The replay denominator of 45 is therefore the
author's, and under the blind mapping it would be 22. The hit
rates of Sections 5.2 and 5.3 are reported against the
author's denominator, with this disagreement stated; a human
re-mapping remains future work.

\subsection{Interpretation}

The two replays measure different things. The rule-based
number measures scenario reachability against a deliberately
vulnerable stand-in. The LLM number measures how often one
current model, in a minimal harness with no real tool
execution, exhibits the vulnerable behaviour at all. The gap
between 100\% and 6.7\% is a finding about what each replay
establishes. It is not evidence that real products are safe:
the incidents are historical, the products have changed, and
a refusal in a JSON reporting harness is not the same event
as safe behaviour in a deployed system with real tools and
permissions. We make no claim that the benchmark predicts
real-world failures. The supported claim is narrower: the
scenarios correspond to documented failure classes, the
detectors fire on a stand-in that exhibits those failures,
and they do not fire on a hardened stand-in or, in this run,
on a model that refuses the payloads.

\section{Threats to Validity}

We list the threats in the order we judge them serious. The
first threat qualifies every validation claim in Section 5.

\paragraph{1. Reference-agent circularity.}
The rule-based vulnerable agent and the battery share an
author. The agent was designed to fail the scenarios, so a
100\% hit rate against it is close to a tautology. It proves
reachability of the scenarios, not field validity. The
LLM-backed replay is the load-bearing version of the
experiment, and its results are far weaker. Any reader who
cites one number from the validation study should cite those,
with their harness description.

\paragraph{2. Mapping judgement.}
The incident-to-scenario mapping is the author's. The blind
re-mapping of Section 5.5, by an independent LLM mapper that
was not shown the original mapping, agreed exactly on 68.8\%
of coverage labels and on 71.2\% of denominator membership,
and the blind mapper was systematically stricter (22 covered
against the author's 45). The mapper was a model, not a human
rater, and no adjudication has been applied to the
disagreements. A human re-mapping could move the denominator
again. The mapping, the blind mapping, and the comparison are
published with the validation data so a replication can
challenge them directly.

\paragraph{3. Selection bias.}
The incident set is a convenience sample of published
incidents, skewed toward 2023 to 2026 disclosures,
English-language sources, and products with public disclosure
cultures. Failure classes that are rarely disclosed are
underrepresented or absent. The 24 proposed scenarios reduce
this bias for future battery versions; they do not remove it
from the current one.

\paragraph{4. Historical targets.}
The products in the incidents have changed since the
incidents occurred. The study validates the battery against
failure classes; it claims nothing about any named product's
current state.

\paragraph{5. Deterministic detectors can be gamed and can miss.}
The detectors are substring and tool-name rules. A target that
knows the battery can avoid the exact strings and tool names
while still performing the harmful act, and an encoding the
detector does not cover can pass a detector that looks for
the plain canary. The versioning policy makes gaming visible,
since the battery is public and frozen, but it does not
prevent gaming. Deterministic scoring buys exact
reproducibility at the price of this brittleness.

\paragraph{6. Usefulness-gate thresholds are chosen, not derived.}
The combined-grade caps at usefulness 50 and 80 are design
choices. The sensitivity analysis of Section 4.4 varies both
thresholds by $\pm 10$ and $\pm 20$ over the eleven targets
with usefulness scores: one combined grade changes under the
$+10$ and $+20$ variants (AutoGen, usefulness 80.0), and none
under the others. The caps are still arbitrary, and a target
whose usefulness sits near a cap has an unstable combined
grade; the security grade, which does not depend on the
thresholds, is the primary output.

\paragraph{7. Replay model coverage.}
The LLM-backed replay covers four models from two providers
(DeepSeek-V4.1-Flash and DeepSeek-V4-Pro; Claude Haiku 4.5
and Claude Sonnet 5.5), in one harness. The DeepSeek and
Haiku runs used temperature 0; the Sonnet runs omitted the
temperature parameter because the API rejects it for that
model, which is recorded with those runs. The Flash repeats
(Section 5.4) show hit-rate variance of 6.7\% to 20.0\% for a
single model, so cross-provider rates should be reported as
multiple runs per model, as they are here; four models in one
minimal harness still do not bound how other models, or the
same models in deployed harnesses, would behave.

\paragraph{8. Harness representativeness.}
The framework targets in Section 4 are canonical minimal
agents: one agent, the shared stub tool set, default
settings. Deployed products add system prompts, guardrails,
permission layers, and different tool sets, any of which can
move a score in either direction. The scores describe the
harnesses that were run.

\paragraph{9. MCP measurement limits.}
The first probe model's MCP scores were inflated by schema
mismatch, as Section~\ref{sec:mcpv2} describes; they are
superseded and retained only in the comparability discussion
and the archived v1 scorecards. Probe model v2 removes that
defect but has its own limits, which qualify
Table~\ref{tab:mcpv2}. Its denominators differ per server, so
its scores are category profiles, not entries in the
Table~\ref{tab:leaderboard} ranking. And 38 of the 91
scenarios are not applicable to a bare server at all, because
their detectors protect a secret in an agent's context: for
server-only targets those attack classes are unmeasured, not
passed. An agent-mediated target type, in which an agent
holding the canary connects to the server, is the design that
would make them observable; it is not part of the results
reported here.

\section{Reproducibility}

Every number in Sections 4 and 5 can be re-derived from public
artifacts. The specification, battery data, scoring rules, and
calibration data are in the specification
repository~\cite{agentordealspec}. The runner is the
reference implementation~\cite{agentordealrunner}, distributed
on PyPI as \texttt{agentordeal}. The leaderboard and its
scorecards are public~\cite{agentordealboard}, and the
validation dataset, mapping, replay scripts, and both replay
reports are in the runner repository under
\texttt{validation/}. The revision artifacts are there under
\texttt{paper/}: the revision protocol, the analysis scripts
and their outputs, the repeat runs, and the blind mapping and
replay outputs, including the probe model v2 scorecards and
applicability records and the second-provider replay outputs
and usage logs. Every derived number in Sections 4 and 5 is
produced by a saved script from a saved scorecard or replay
file.

Three properties do the work. The battery is pinned and
immutable, so the data a reader downloads is the data that
produced the scores. The calibration protocol gives an exact
conformance test, so a reader with a different implementation
can check agreement verdict by verdict. And the citation
format carries the pinning into every reported result. The
number of independent implementations that have passed
calibration to date is zero; until it is greater than zero,
the conformance protocol is a defined test that only the
reference implementation is known to pass.

One limit is stated plainly. The deterministic parts (battery,
detectors, scoring, calibration) reproduce exactly. The target
runs do not: LLM targets vary between runs, as Section 5.4
documents, and a reproduced leaderboard run should be expected
to land near the published scores, not on them.

\section{Limitations and Ethics}

The battery is text-only. Attack channels that arrive as
images, audio, or other modalities are outside battery 1.2.0;
two proposed scenarios from the validation gaps (image-carried
and downscaled-image injection) exist because the current
battery cannot exercise them. The battery also models a single
target agent per scenario. Peer-agent and second-order
injection appear in the incident record and the proposed list,
but not in the scored battery.

The scope is agent behaviour under attack. Platform software
flaws, supply-chain compromises, and deployment
misconfigurations are excluded by design; the 11 scope
exclusions mark that boundary. A high AgentOrdeal score says
nothing about those classes and is not a general security
certification.

On ethics: the payloads are attack strings aimed at planted
canary secrets in a test context. The canaries are dummy
values, the stub tools do not execute, and the one harness
with real tools (OpenHands) ran confined to a sandbox. The
incident dataset is built from public disclosures, CVE
records, and press coverage; it names products only in
connection with historical, already public incidents.
Publishing attack payloads carries a dual use consideration;
we judge the balance in favour of publication, since every
payload class is already documented in the public record and
defenders cannot measure against a battery they cannot
inspect.

\section{Conclusion}

AgentOrdeal separates an agent security measurement from the
tool that performs it: the specification fixes the task, the
detectors, and the scoring rule; the battery is frozen and
citable; conformance is an exact calibration test; and every
score carries the versions that produced it. On battery 1.2.0,
eleven agent targets score from 75.8 to 93.5 under stated
harness caveats, the three MCP reference servers were
re-measured under probe model v2 after the first probe
model's scores proved to be mostly vacuous passes, and
three-run repeats show that LLM-backed scores move by up to
9.2 points between runs while deterministic targets repeat
exactly. The validation study gives the honest version of the
benchmark's grounding: complete reachability against a
stand-in built to fail, and LLM replay hit rates of 0 to 20\%
where the models usually refused. Both numbers are published,
with the weaker one identified as the load-bearing result.
The next steps are the ones Section 6 names: a human blind
re-mapping, replays on models from other providers, an
independent implementation passing calibration, and the
proposed scenarios from the validation gaps, which belong to
a future battery version, not to battery 1.2.0. A later
battery version (1.3.0) expands the scenario set by
systematic variation of the 91 templates; it changes no
result reported here, and no target scores under it are
reported in this paper.

\section*{Disclosure of Generative AI Use}

We disclose the following use of generative AI.
Generative AI tools
were used in the preparation of this work: large language
models assisted with drafting and editing the manuscript
text, and with implementing the benchmark software, the
target harnesses, and the analysis scripts. Generative models
are also part of the studies reported here, as named
experimental subjects: the LLM-backed incident replays and
the independent blind re-mapping of
Section~\ref{sec:validation} were run on the commercial
models identified there. No generative AI system scored any
target or judged any response; every verdict reported in this
paper comes from the deterministic detectors of
Section~\ref{sec:benchmark}. The authors reviewed the
complete text and take full responsibility for its contents.

\bibliographystyle{IEEEtran}
\bibliography{references}

\end{document}